\documentclass[10pt,conference]{IEEEtran}

\usepackage[utf8]{inputenc}
\usepackage[T1]{fontenc}
\usepackage{graphicx}
\usepackage{amsmath,amssymb,amsfonts}
\usepackage{booktabs}
\usepackage{multirow}
\usepackage{xspace}
\usepackage{microtype}
\usepackage{xcolor}
\usepackage{float}
\newcommand{\up}[1]{\textcolor{green!50!black}{#1}}

\usepackage{url}
\usepackage{tikz}
\usetikzlibrary{arrows.meta,positioning}
\usepackage[colorlinks=true,linkcolor=blue,citecolor=blue,urlcolor=blue]{hyperref}

\newcommand{\looplab}{\textsc{LoopLab}\xspace}
\newcommand{\avb}{AstroVisBench\xspace}
\newcommand{\rqoneq}{How many revision rounds does \looplab need to match single-pass generation by frontier models?}
\newcommand{\rqtwoq}{What is the impact of revision rounds on the performance of \looplab?}
\newcommand{\rqtwooneq}{What is the impact of the revision budget on the performance of \looplab?}
\newcommand{\rqtwotwoq}{What is the impact of the round selection on the performance of \looplab?}
\newcommand{\rqthreeq}{What failure modes remain at the largest revision budget of the 122B \looplab?}

\title{How Far Is a Local Self-Adaptive Agent from Frontier Models on Scientific Code?}

\author{%
 \IEEEauthorblockN{Wannita Takerngsaksiri\IEEEauthorrefmark{1}, Manya Mahajan\IEEEauthorrefmark{1}, Scott Barnett\IEEEauthorrefmark{1}}
 \IEEEauthorblockA{\IEEEauthorrefmark{1}Applied Artificial Intelligence Initiative (A2I2), Deakin University, Melbourne, Australia}
}

\hypersetup{pdfauthor={},pdftitle={},pdfsubject={},pdfkeywords={},pdfcreator={}}

\begin{document}
\maketitle

\begin{abstract}
Autonomous research agents built on large language models (LLMs) now generate the code behind scientific results, and such code often runs yet is scientifically wrong.
To mitigate this, in software engineering, iterative code refinement, which later evolved into self-adaptive agents, is known to improve results on unit-test benchmarks.
However, little has been measured on scientific code.
In addition, while frontier models lead across benchmarks, open-weight models that run locally have grown capable of narrowing the gap, and they can be used where the data of an ongoing study must stay in-house.
Therefore, our main research question is to assess how far a local self-adaptive agent is from frontier models on scientific tasks.
In this paper, we introduce \looplab, a harness that runs a self-adaptive coding agent, which executes code, inspects the outcome, and revises based on feedback.
We conducted an extensive experiment of \looplab on 70 \avb notebooks with two local models, qwen3.5:122b and qwen3.8:27b, analyzing the revision budget up to 30.
We compare each budget against three single-pass frontier models.
Our findings show that (1) on output correct of processing tasks, the 122B reaches Gemini 3.1 Pro, GPT-6 Sol and Claude Opus 5 within two, three, and five rounds respectively, and by thirty rounds leads all three significantly; (2) the improvement comes early, as both models separate from their first-pass by the second round and no increase after the eighth round is significant; and (3) for the 122B, committing the best round rather than the last round increases runs error-free by up to 22.9\% and output correct by up to 15.8\%, at no added cost. 
We also observe an \emph{oracle gap}, the share of code that runs error-free yet is not output correct, of 8.8\% to 35.7\% depending on the model, task type and budget. 
This gap suggests the need to improve the scientific knowledge of agents, which the loop cannot supply.

\end{abstract}


\section{Introduction}
\label{sec:introduction}


Autonomous research agents (e.g., The AI Scientist~\cite{yamada2025aiscientistv2}, AI Cosmologist~\cite{moss2025aicosmologist}, Denario~\cite{denario2025}) increasingly generate the code that produces scientific results, from data processing pipelines to the figures that appear in papers.
However, recent studies show that the limitation of these systems is not in generating ideas but in executing them reliably~\cite{rawat2026plausible, replicationbench2025, si2025ideation}.
Scientific code generated by large language models (LLMs) fails in a specific way: it often runs without error, yet produces scientifically wrong outputs (e.g., a physically inconsistent posterior), and the agent does not notice~\cite{rawat2026plausible}.
On \avb, a benchmark of 864 astronomy tasks, the best frontier model crashes on 31\% of the processing tasks and produces a visualisation the judge rates free of errors only 15.7\% of the time~\cite{joseph2025astrovisbench}.

Prior works in research agents mitigate this with an iterative revision loop: execute the generated code, inspect the outcome (e.g., error traces or the rendered plot), and revise~\cite{chen2024selfdebug, yang2024matplotagent, jiang2025aide}.
However, existing systems that use such loops (e.g., AI-Driven Exploration (AIDE)~\cite{jiang2025aide}, SciDER~\cite{scider2026}) report end-to-end results without ablating what the loop contributes.
In unit-test benchmarks, recent studies measure the effect of loop rounds on the pass/fail metric, finding most of the gain in the first two to four rounds~\cite{arimbur2026howmanytries, kiecker2026threemagic, adnan2025debuggingdecay}.
Yet little has been analysed on the impact of revision rounds for scientific tasks where the code can \textit{run} but is \textit{scientifically wrong}.

In addition, while frontier agents (e.g., Codex~\cite{openai2026codex}, Claude~\cite{anthropic2026claude}, Gemini~\cite{google2026gemini}) lead across benchmarks, there are concerns about data confidentiality.
Data of an ongoing study often cannot leave the institution~\cite{nixon2026agenticcoding}, specifically observational data that carry a proprietary period~\cite{eso2026dataaccess}.
Hence, open-weight models, which run locally, could play an essential role in the solutions. 
In particular, now that the gap between local models and the frontier has narrowed~\cite{cottier2024openmodels}, it is worth studying how far a local model is from frontier models on scientific tasks.

\textit{In this paper}, we introduce \looplab, a harness that runs a self-adaptive coding agent, an agent that generates code, executes the Jupyter notebook, inspects the outcome and revises based on a critic agent's feedback.
We use \avb~\cite{joseph2025astrovisbench}, a benchmark designed to evaluate LLMs on scientific computing and data visualisation workflows within the field of astronomy and astrophysics. 
The benchmark provides an end-to-end evaluation and shows a significant gap in the ability of state-of-the-art models with room for improvement.
We conducted an extensive experiment of \looplab on 70 \avb notebooks with two open-weight local models, \texttt{qwen3.5:122b}~\cite{qwen3.5} and \texttt{qwen3.8:27b}~\cite{qwen38} (i.e., the 122B and the 27B).
Up to a maximum budget of 30 rounds, each \looplab round is scored and compared against three frontier baseline models: Claude Opus 5~\cite{anthropic2026opus5}, GPT-6 Sol~\cite{openai2026sol6} and Gemini 3.1 Pro~\cite{google2026geminipro}.
Then, we analyse how the revision budget and the round selection affect \looplab's performance, and we conduct a human analysis of the failure modes that remain at the end of the full budget.
Through the extensive experiment, we answer the following research questions:




\begin{description}
  \item[\textbf{RQ1.}] \textbf{\rqoneq}

  The finding shows that on output correct of processing tasks, the 122B reaches Gemini 3.1 Pro, GPT-6 Sol and Claude Opus 5 within two, three, and five rounds respectively. 
  In fact, the 122B significantly surpasses all three frontier models on both runs error-free and output correct of processing tasks by the end of 30 rounds, and the 27B draws level with two of them.
  

  \item[\textbf{RQ2.}] \textbf{\rqtwoq}

  We study the loop impact in two sub-questions:
  \begin{description}
  [\IEEEsetlabelwidth{RQ2.1.}\setlength{\IEEElabelindent}{-0.2em}]
    \item[\textbf{RQ2.1.}] \textbf{\rqtwooneq}

    The finding shows that the improvement comes early. 
    Both models separate from their first-pass by the second round, and no increase after the eighth round is significant.
    
    \item[\textbf{RQ2.2.}] \textbf{\rqtwotwoq}

    The finding shows that, for the 122B, selecting the best round based on the critic agent's grade rather than the last round increases runs error-free by up to 22.9\% and output correct by up to 15.8\%, at no added cost.
    
  \end{description}
  \item[\textbf{RQ3.}] \textbf{\rqthreeq}

  The finding shows that the failures that survive 30 rounds are most often code that runs with a wrong method.
  We also observe that the critic agent grades such code 8 or above almost as often as correct code (81\% against 86\%), so the loop struggles to distinguish scientifically wrong code from right code. 
  This suggests the need to improve the scientific knowledge of agents, which the loop cannot supply.
\end{description}

This paper makes the following contributions:
\begin{itemize}
  \item We present, to our knowledge, the first revision-budget curve for a self-adaptive coding agent on scientific code, separating runs error-free from output correct.
  \item We compare \looplab with frontier models, analyse the revision budget and round selection, and conduct a human analysis of the failure modes at the full revision budget.

  \item We release \looplab, the harness with its \avb adapter, scripts, and per-round traces, as a replication package~\cite{looplab2026replication}.
\end{itemize}

\section{Background and Related Work}
\label{sec:related-work}


\subsection{Agents for Scientific Code and Their Benchmarks}
\label{sec:related-work:agents}

End-to-end research agents automate the pipeline from idea to manuscript, for machine-learning research~\cite{lu2024aiscientist, yamada2025aiscientistv2, yamada2026endtoend} and for astronomy~\cite{moss2025aicosmologist, cmbagent2025, denario2025, wang2024starwhisper}.
Most of these agents run their code in an execute-and-revise loop, and audits find that reliable execution, not ideation, is the bottleneck: agents produce plausible but silently incorrect computations~\cite{rawat2026plausible}, frontier agents replicate under 20\% of the results of astrophysics papers~\cite{replicationbench2025}, and executed LLM-generated ideas underperform their human counterparts~\cite{si2025ideation}.
Moreover, previous work evaluates these agents as a whole (i.e., end-to-end), so the execution loop inside them is not measured.
The evaluation also focuses on ML engineering (e.g., MLE-bench~\cite{mlebench2024}) or data-driven discovery (e.g., ScienceAgentBench~\cite{chen2024scienceagentbench}, SciCode~\cite{scicode2024}) rather than scientific computing and visualisation.
\avb~\cite{joseph2025astrovisbench} covers that setting, scoring a data variable and a figure separately over 864 tasks from 110 professional astronomy notebooks, but \avb evaluates a single generation per task, in which the strongest model crashes on 31\% of the processing tasks.

Different from previous works, this paper measures the revision loop that prior agents assume, in terms of the revision budget and round selection, and extends the evaluation on \avb beyond the benchmark's single-pass setting.

\subsection{Local and Frontier Models}
\label{sec:related-work:local}

Open-weight models are an alternative to frontier models for institutions whose data must stay in-house. The data of an ongoing study often cannot leave the institution, under governance rules for personal data or the proprietary period of an observatory~\cite{eso2026dataaccess}, so a frontier API, which is served by its provider, is not always available~\cite{nixon2026agenticcoding}. An open-weight model releases its weights and can be deployed on local hardware, where the data never leaves. The capability gap between the two has narrowed over time. In 2024, the best open-weight models reached capabilities that the frontier had reached about one year earlier~\cite{cottier2024openmodels}. Since then, open-weight models have become comparable to proprietary models on domain tasks, such as biomedical question answering~\cite{stachura2025openweight}. On data-preparation code for a population study, models of 31--35B parameters complete most of the tasks on local hardware~\cite{nixon2026agenticcoding}. Where a frontier call is allowed, prior work routes each query to a small or a large model by its predicted difficulty. Hybrid LLM~\cite{ding2024hybrid} makes up to 40\% fewer calls to the large model with no drop in quality, and RouteLLM~\cite{ong2025routellm} reduces cost by more than half at the same quality. These routers decide before generation, from the query alone, and the small model is given one attempt.

Different from previous works, this paper gives the local model a revision loop and measures how many rounds the local model needs to reach a frontier model's single pass.
This research informs a team with in-house data how far a local model with a revision loop is from a frontier model.

\subsection{Iterative Code Refinement}
\label{sec:related-work:refinement}

Iterative refinement lets a model revise its own output from feedback.
Self-Refine~\cite{madaan2023selfrefine} established the generate-feedback-refine pattern with one model in all three roles, and later work showed that feedback must be grounded, since self-critique without an external signal is unreliable~\cite{huang2024selfcorrect} and execution results are the signal that helps most for code~\cite{chen2024selfdebug, olausson2024selfrepair}.
Two questions about the loop have been studied since then.
First, on the revision budget, using test case evaluation, most of the gain arrives within the first two to four repairs and decays over subsequent attempts~\cite{arimbur2026howmanytries, kiecker2026threemagic, adnan2025debuggingdecay}.
Second, on the round selection, AIDE~\cite{jiang2025aide} and AIRA~\cite{toledo2025aira} keep the best node of a solution tree, steered by a scalar task metric.
These studies mostly measure the loop on general programming tasks with a pass/fail test oracle, or on ML engineering with a task metric.

Different from previous works, this paper studies the impact of the revision round on scientific code, where the runs error-free and the output correct are scored separately.
This research tests how much of the loop's benefit remains when there is no test oracle, and the correctness can only be estimated.

\begin{figure*}[ht]
    \centering
    \includegraphics[width=\textwidth]{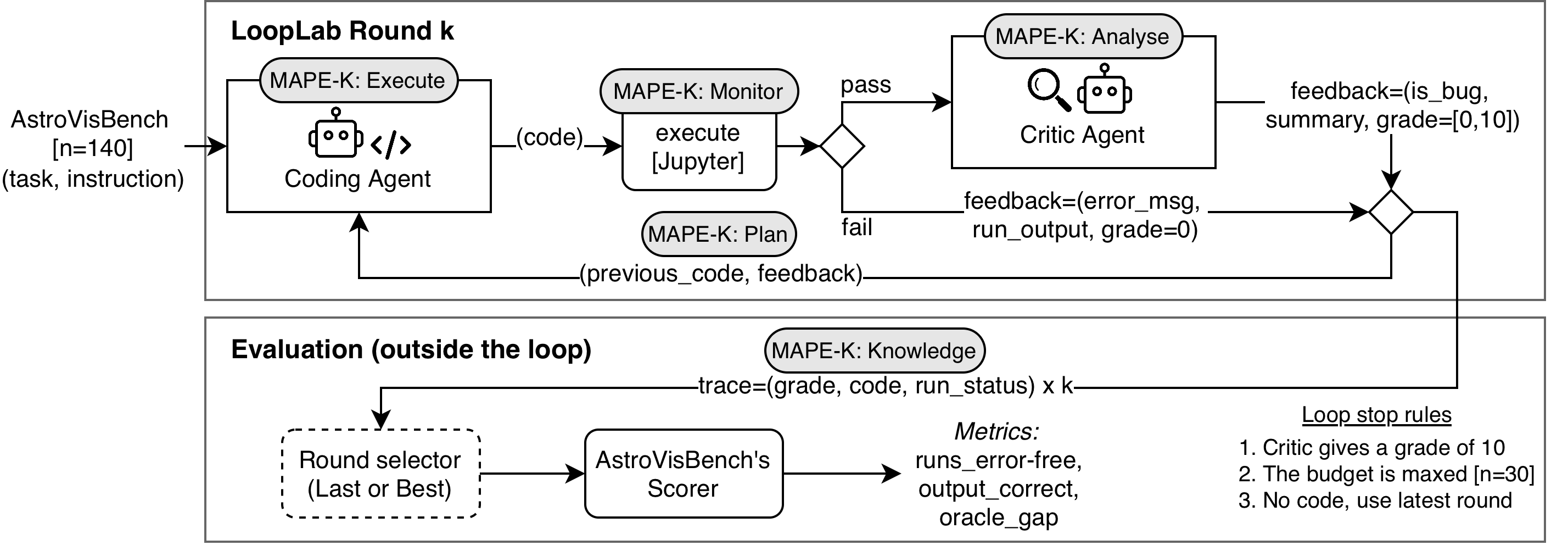}
    \caption{An Overview of \looplab}
    \label{fig:overview}
\end{figure*}

\subsection{Self-Adaptive Agents}
\label{sec:related-work:sas}

A self-adaptive system closes a feedback loop over a managed system.
The MAPE-K reference model describes this loop in four stages, which monitor the system, analyse the observations, plan an adaptation and execute the adaptation, over a shared knowledge base~\cite{kephart2003autonomic, weyns2020sas}.
Recent work introduces LLMs into this loop.
Li et al.~\cite{li2024llmsas, li2025genaisas} identify where an LLM can serve each of the four stages and identify hallucination as the main risk when an LLM produces the adaptation.
Subsequent systems use the LLM to generate adaptation strategies at run time~\cite{donakanti2024reimagining}, to reason about situations the design did not anticipate~\cite{maia2026maper}, and to extend a running system with generated functions~\cite{fahim2026selfevolve}.
The closest mechanism to ours is Healer~\cite{sun2026healer}, which generates error-handling code when a program raises an unanticipated runtime error so that execution can continue.
In Healer, the loop is triggered by an error and ends when execution resumes. 

Different from these works, which adapt a running system at run time, this paper studies a self-adaptive agent that adapts code at development time.
The agent revises code that runs and code that fails, based on the critic agent's grade.
This research tests whether such a loop restores scientific correctness or only executability.

\section{Study Design}
\label{sec:methodology}

\subsection{The \looplab Harness}
\label{sec:methodology:harness}

\textbf{\looplab} is a harness that runs a self-adaptive coding agent, an agent that generates code, executes the notebook, inspects the outcome and revises the code output based on the feedback of the execution error and critic agent.
Figure~\ref{fig:overview} shows an overview of \looplab.

\textit{Design.}
We aim to keep the loop simple, with the minimum set of components that other work has verified as successful.
The first motivation is The AI Scientist~\cite{lu2024aiscientist,yamada2025aiscientistv2} and AIRA~\cite{toledo2025aira}, whose agents run in a loop to carry out machine-learning engineering tasks, where a scalar task metric steers the search under various search policies.
The second is execution feedback, which roughly doubles the success on scientific code (16.7\% to 32.4\% on ScienceAgentBench~\cite{chen2024scienceagentbench}).
We combine them in the \looplab design.
All the prompts can be found in the replication package.
\begin{enumerate}
    \item \textit{Coding Agent:} Given a task (the preceding notebook cells and a natural-language query), the LLM-based coding agent generates candidate code.
    \item \textit{Execute:} The code is executed in an isolated subprocess (a fresh Jupyter kernel per round) with a timeout; the executor captures standard output, cleaned tracebacks, and any rendered figures.
    If a round \textit{fails} (i.e., cell crashes), the feedback returns the error type, terminal output, and the round is graded zero without a critic call.
    \item \textit{Critic Agent: } If a round \textit{passes} (i.e., runs successfully), the critic agent reviews the task, code, and terminal output, then returns a structured verdict (is\_bug, a summary of what is wrong and how to fix it, and a 0--10 grade), following the schema of AIDE~\cite{jiang2025aide}.
    \item \textit{The Loop: } The coding agent then revises its code given the feedback, and the loop repeats until the critic returns a perfect grade of 10 or the budget is spent.
    A round that returns no code ends the loop on the latest round.
\end{enumerate}


\looplab then selects a round to commit from two types of rounds: the \emph{last round}, which is the round the loop ends on, or the \emph{best round}, which is the round that runs without error and receives the highest grade from the critic agent.
Both read the recorded grades, so round selection adds no model call.

The loop follows the MAPE-K reference model~\cite{kephart2003autonomic}. The execution step monitors the generated code, the critic agent analyses the execution output, the revision prompt plans the change, and the coding agent executes the change, while the per-round trace serves as the knowledge base from which \looplab selects the round to commit.


\subsection{Dataset and Tasks}
\label{sec:methodology:tasks}


\textbf{\avb~\cite{joseph2025astrovisbench}} is an astrophysics benchmark designed to evaluate how well LLMs and AI agents perform scientific computing and data visualisation tasks in the astronomy field.
The benchmark consists of 432 \textit{processing} tasks (compute a data variable) and 432 \textit{visualisation} tasks (render a plot), extracted from 110 Jupyter notebooks.
We randomly select 70 notebooks; each yields a processing task and a visualisation task, thus 140 tasks in total.
The agent only writes the specified cell; the rest of each notebook remains as a reference.

\subsection{Experimental Setup}
\label{sec:methodology:setup}

\looplab runs on 70 notebooks, with a revision budget of $K{=}30$ rounds.
Each round is recorded and scored by the original evaluation pipeline of \avb at every $k \in \{1,\dots,30\}$.
We consider $k=1$ as the \textit{first-pass}. 
The agent generates and executes its first round before any feedback exists, so the first-pass is a model baseline with no loop revision.

\textit{Model:} We run two open-weight models from Qwen locally through Ollama~\cite{ollama2026ollama} as the base LLMs.
Each model acts as both a coding agent and a critic agent in its own setting.

\begin{itemize}
    \item \textbf{\texttt{Qwen3.5:122b\footnote{https://ollama.com/library/qwen3.5}}}\cite{qwen3.5}: a mixture-of-experts model with a total of 122B parameters and 10B active parameters.
    
    \item \textbf{\texttt{Qwen3.8:27b\footnote{https://ollama.com/library/qwen3.8}}}\cite{qwen38}: a dense model with 27B parameters recently released in August 2026.
\end{itemize}

\textit{Compute:} 
We run the experiment on a GIGABYTE AI TOP ATOM with the NVIDIA GB10 Grace Blackwell superchip (20-core Arm CPU, 128 GB of unified memory shared by CPU and GPU), Ubuntu 24.04 and CUDA 13.0.
The 122B's run took 157 hours (64.5 minutes per task, 3.1 per round) and the 27B's 130 hours (53 minutes per task, 1.9 per round).
Scoring took 147 hours in total (about two hours per full run over 140 tasks; 68 full runs, i.e., 30 budgets for each local model, five last-round budgets, and three baselines).

\subsection{Baselines}
\label{sec:methodology:baselines}

\begin{figure*}[t!]
\centering
\resizebox{\textwidth}{!}{\input{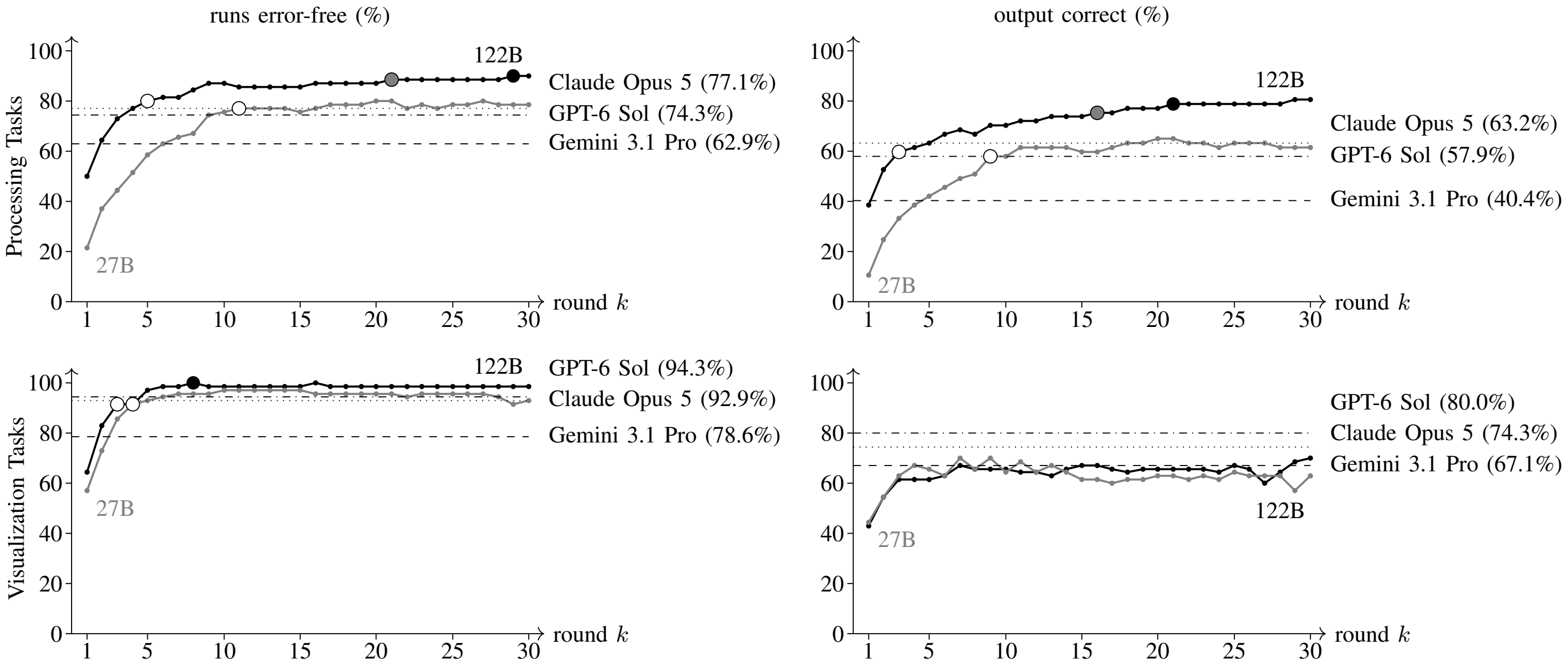}}
\caption{(RQ1) Best-round rate per budget (122B black, 27B grey) against each frontier model's single-pass rate.
Dots mark the first separating round (black Opus 5, grey GPT-6 Sol, white Gemini 3.1 Pro).}
\label{fig:rq1_rounds}
\end{figure*}

\begin{table*}[t]
\centering
\caption{(RQ1) Round at crossing and separating budgets (cross.\ / sep.) against each frontier model. A dash means never within 30 rounds.}
\label{tab:rq1_crossing}
\begin{tabular}{lcccccccc}
\toprule
& \multicolumn{4}{c}{122B} & \multicolumn{4}{c}{27B} \\
\cmidrule(lr){2-5}\cmidrule(lr){6-9}
& \multicolumn{2}{c}{Processing} & \multicolumn{2}{c}{Visualization} & \multicolumn{2}{c}{Processing} & \multicolumn{2}{c}{Visualization} \\
\cmidrule(lr){2-3}\cmidrule(lr){4-5}\cmidrule(lr){6-7}\cmidrule(lr){8-9}
Baseline & \shortstack{Runs\\error-free} & \shortstack{Output\\correct} & \shortstack{Runs\\error-free} & \shortstack{Output\\correct} & \shortstack{Runs\\error-free} & \shortstack{Output\\correct} & \shortstack{Runs\\error-free} & \shortstack{Output\\correct} \\
\midrule
Claude Opus 5  & 4 / 29 & 5 / 21 & 5 / 8$^{\ddag}$ & --- / --- & 11 / --- & 18 / --- & 5 / --- & --- / --- \\
GPT-6 Sol      & 4 / 21 & 3 / 16 & 5 / --- & --- / --- & 9 / --- & 9 / --- & 6 / --- & --- / --- \\
Gemini 3.1 Pro & 2 / 5 & 2 / 3 & 2 / 3 & 7 / --- & 6 / 11$^{\ddag}$ & 5 / 9$^{\ddag}$ & 3 / 4 & 4 / --- \\
\bottomrule
\end{tabular}

\vspace{2pt}
{\scriptsize $\ddag$: at the margin, the interval excludes zero while the exact McNemar $p$ is just above $0.05$ ($0.063$ at $k{=}8$, $0.064$ at $k{=}9$, $0.053$ at $k{=}11$).}
\end{table*}

We use three frontier models running a single-pass generation as baselines. 
Additionally, we include each local model's own first-pass row as its fourth baseline.

\begin{itemize}
    \item \textbf{Claude Opus 5~\cite{anthropic2026opus5}} is a frontier model from Anthropic. 
    We run \texttt{claude-opus-5} through their API, which costs \$6.70 for the full 140-task run. 
    
    \item \textbf{GPT-6 Sol~\cite{openai2026sol6}} is a frontier model from OpenAI. 
    We run \texttt{gpt-6-sol} through their API, which costs \$1.58 for the full 140-task run. 
    
    \item \textbf{Gemini 3.1 Pro~\cite{google2026geminipro}} is a frontier model from Google. 
    We run \texttt{gemini-3.1-pro-preview} through their API, which costs \$7.12 for the full 140-task run. 
\end{itemize}


\subsection{Metrics}
\label{sec:methodology:metrics}

We use the official \avb pipeline and report four metrics across processing and visualisation tasks as follows:

\begin{itemize}
  \item \textbf{Runs error-free (processing)}, or processing executability, is the share of processing tasks whose committed code runs without raising an error.
  \item \textbf{Output correct (processing)} is the benchmark's correctness test for processing tasks~\cite{joseph2025astrovisbench}.
  Each reference variable is compared with the generated variables, and the task passes when every variable is matched within a distance threshold. 
  Specifically, in the \avb scorer, distance is cosine for arrays, scaled absolute difference for scalars, and DeepDiff's distance for other objects; a variable passes when its distance is below 0.1.
  
  \item \textbf{Runs error-free (visualisation)}, or visualisation executability, is the share of visualisation tasks whose code runs without raising an error (a run that renders zero or more than one figure still counts and is then marked \textit{VisFail} by the judge).
  
  \item \textbf{Output correct (visualisation)} is the benchmark's correctness test for visualisation tasks. 
  An LLM judge rates the plot as \{\textit{No Error, Minor Error, Major Error, or VisFail} (i.e., zero or more than one figure rendered)\}, and the task passes when the verdict is \textit{No Error} or \textit{Minor Error}.
  Note that the original paper uses Claude Sonnet 3.5 as the LLM judge.
  We use \texttt{claude-sonnet-5}~\cite{anthropic2026sonnet5}, since the 3.5 version is retired.
\end{itemize}

Additionally, we also calculate the \emph{oracle gap}, which is the difference between the runs error-free and the output correct metrics.
In other words, the share of code that runs yet is scientifically wrong (fails the benchmark's correctness test).

It is also worth noting that the critic agent never sees the rendered figure; the agents read the code and the execution output only.
Therefore, in this version, the visualisation gap is invisible to the loop by construction, and the processing gap is visible only when a wrong result raises an error.



\subsection{Methodology and Analysis}
\label{sec:methodology:analysis}

\begin{table}[ht]
\centering
\caption{The nine failure codes of RQ3.}
\label{tab:rq3_codes}
\resizebox{\linewidth}{!}{
\begin{tabular}{l|l} 
\toprule
Code & Meaning \\
\midrule
Wrong method        & Wrong algorithm or approach for the task \\
Wrong parameter     & Right approach, wrong values, units or settings \\
Incomplete          & A required step or output is missing \\
Presentation        & Computation fine, plot, axes or labels wrong \\
Valid alternative   & A defensible answer the strict reference rejects \\
No usable plot      & Ran, but no usable figure was rendered \\
Crash (code logic)  & The code's own error stopped it \\
Crash (environment) & A service, network or timeout error no revision can fix \\
Unclear             & The evidence does not decide one code \\
\bottomrule
\end{tabular}
}
\end{table}

Our experiment compares two outcomes of the same notebook, so we test the significance of each paired difference with the exact McNemar test~\cite{mcnemar1947note} and give its confidence interval by Newcombe's score interval for paired proportions~\cite{newcombe1998paired}.
When several comparisons answer one question, we adjust their $p$-values with Holm's correction~\cite{holm1979simple}.

\paragraph{Rounds to match (RQ1)}
For each local model, baseline and metric we report two budgets: a crossing budget and a separating budget.
The \emph{crossing budget} is the smallest $k$ at which the agent's rate reaches the baseline's rate.
The \emph{separating budget} is the smallest $k$ at which the agent's rate is significantly higher than the baseline's rate, that is, the 95\% confidence interval of the difference is above zero.
At the full budget, we also test each local model against its own first-pass and the three frontier models, Holm-adjusted over these four comparisons per metric.

\paragraph{Budget and round selection (RQ2)}
We report the rate at five budgets, $k \in \{1, 3, 8, 15, 30\}$, from the full curve.
For RQ2.1, we report the smallest $k$ at which the agent's rate is significantly higher than its own first-pass rate ($k{=}1$), based on the 95\% confidence interval of the difference, and test whether the second half of the budget (15 against 30) adds a significant step.
For RQ2.2, we compare the best-round rule against the last-round rule at the same budgets on the same tasks, Holm-adjusted over the budgets per metric.

\paragraph{Failure coding (RQ3)}
\label{sec:methodology:failures} 

Partially inspired by Rawat and Flek~\cite{rawat2026plausible},
we define nine failure mode codes (Table~\ref{tab:rq3_codes}).
The second author then coded every task the benchmark scored wrong at the 122B's thirtieth round into one of nine codes.
For each task, the coder sees the task text, the committed code beside the reference code, and the benchmark's evidence for its verdict.
Alongside each code, we also report the benchmark's verdict and the critic agent's grade.

\section{Results}
\label{sec:results}


\subsection*{RQ1. \rqoneq}
\label{sec:results:rq1}

Figure~\ref{fig:rq1_rounds} shows the results of RQ1 on the best-round revision curve ($K$=$30$) comparing \looplab with the frontier baselines.
Table~\ref{tab:rq1_crossing} shows the results of RQ1 on the crossing budget (the first $k$ that matches) and the separating budget (the first $k$ that is significantly higher).
Our findings show that:
\begin{itemize}
  \item \textbf{\looplab matches the frontier within a few rounds, while a significant lead requires more.}
  Single-pass, Claude Opus 5 and GPT-6 Sol lead the 122B's own first-pass on processing output correct by $+24.6\%$ ($p=0.007$) and $+19.3\%$ ($p=0.052$), while Gemini 3.1 Pro levels with 122B ($+1.8\%$, $p=1$).
  The 122B reaches Gemini's rate at $k{=}2$, GPT-6 Sol's at $k{=}3$ and Opus 5's at $k{=}5$; its lead becomes significant at $k{=}3$, $k{=}16$ and $k{=}21$ (Table~\ref{tab:rq1_crossing}).
  The 27B reaches the three at $k{=}5$, $k{=}9$ and $k{=}18$, and separates from Gemini only, at the margin.
  At this sample size, a 95\% interval is 24\% to 36\% wide, so the budget in which the agent catches up and the budget in which the lead is significant are different answers.
  \item \textbf{On processing tasks, \looplab with the 122B exceeds all three frontier models on both executability and output correct, and the 27B draws level with two of them.}
  At thirty rounds the 122B leads Opus 5 by $+17.5\%$ output correct and $+12.9\%$ executability (Holm $p=0.021$ and $0.038$), GPT-6 Sol by $+22.8\%$ and $+15.7\%$ ($p=0.021$ and $0.038$), and Gemini by $+40.4\%$ and $+27.1\%$ ($p<0.001$).
  The 27B at thirty rounds is level with Opus 5 and GPT-6 Sol and ahead of Gemini by $+21.1\%$ ($[+4.4, +36.0]$) and $+15.7\%$ ($[+2.9, +27.9]$).
  \item \textbf{On visualisation tasks, \looplab closes the executability gap, but not the output-correct gap.}
  On visualisation code that runs, both models pass all three frontier models by round 6, and the 122B separates from Gemini at $k{=}3$ and Opus 5 at $k{=}8$ (at the margin).
  On visualisation output correct, the 122B never reaches Opus 5 or GPT-6 Sol within thirty rounds (70.0\% against 74.3\% and 80.0\%, $p \geq 0.19$) and crosses Gemini at $k{=}7$ without separating.
  We attribute this to the critic agent, which reads the code and the execution output but not the figure, so errors in the figure are outside its feedback (Section~\ref{sec:methodology:metrics}).
\end{itemize}

Note that the reference variables of 13 of the 70 notebooks cannot be loaded from the benchmark's released cache, so no model can pass the processing correctness test on the benchmark.
Processing output correct is therefore reported over the remaining 57 notebooks, and every other measure over all 70.

\subsection*{RQ2. \rqtwoq}
\label{sec:results:rq2}
We answer this research question through two sub-questions.

\begin{table}[t]
\centering
\caption{(RQ2.1) Performance at five revision budgets, committing the best round. Marks test the increase from the budget above.}
\label{tab:rq2_curve}
\resizebox{\linewidth}{!}{
\begin{tabular}{lcc|ccc|c}
\toprule
& \multicolumn{3}{c}{Processing} & \multicolumn{3}{c}{Visualization} \\
\cmidrule(lr){2-4}\cmidrule(lr){5-7}
$k$ & \shortstack{Runs\\error-free} & \shortstack{Output\\correct} & \shortstack{Oracle\\gap} & \shortstack{Runs\\error-free} & \shortstack{Output\\correct} & \shortstack{Oracle\\gap} \\
\midrule
\multicolumn{7}{l}{\emph{122B}} \\
1  & 50.0 & 38.6 & 12.3 & 64.3  & 42.9 & 21.4 \\
3  & 72.9\,*** & 59.6\,** & 12.3 & 91.4\,*** & 61.4\,** & 30.0 \\
8  & 84.3\,* & 66.7 & 15.8 & 100.0 & 65.7 & 34.3 \\
15 & 85.7 & 73.7 & 10.5 & 98.6  & 67.1 & 31.4 \\
30 & 90.0 & 80.7 & 8.8  & 98.6  & 70.0 & 28.6 \\
\midrule
\multicolumn{7}{l}{\emph{27B}} \\
1  & 21.4 & 10.5 & 14.0 & 57.1 & 44.3 & 12.9 \\
3  & 44.3\,*** & 33.3\,*** & 15.8 & 85.7\,*** & 62.9\,** & 22.9 \\
8  & 67.1\,** & 50.9\,* & 19.3 & 95.7 & 65.7 & 30.0 \\
15 & 75.7 & 59.6 & 17.5 & 97.1 & 61.4 & 35.7 \\
30 & 78.6 & 61.4 & 17.5 & 92.9 & 62.9 & 30.0 \\
\bottomrule
\end{tabular}
}

\vspace{5pt}
{\scriptsize Exact McNemar: *** $p<0.001$, ** $p<0.01$, * $p<0.05$; unmarked $p>0.05$.}
\end{table}

\textit{RQ2.1. \rqtwooneq}
Table~\ref{tab:rq2_curve} shows the results of RQ2.1, where we analyse the oracle gap between the runs error-free and the output correct on each round.
Our findings show that:

\begin{itemize}
  \item \textbf{Revision increases both executability and output correct, but the oracle gap does not significantly shrink.}
  Over thirty rounds the 122B's processing runs error-free increases from 50.0\% to 90.0\% and its output correct from 38.6\% to 80.7\%.
  The 27B's rates increase from 21.4\% to 78.6\% and from 10.5\% to 61.4\% (Table~\ref{tab:rq2_curve}).
  Both visualisation measures also increase.
  The oracle gap (the share of code that runs yet is wrong) does not change significantly on processing (122B 12.3\% at first-pass and 8.8\% at thirty rounds, $p=0.73$; 27B 14.0\% and 17.5\%, $p=0.63$), and on visualisation it widens for the 27B (12.9\% to 30.0\%, $p=0.008$) but not significantly for the 122B (21.4\% to 28.6\%, $p=0.27$).
  The unchanged share hides movement underneath, as the 122B repairs 5 of its 7 wrong first-pass notebooks while 3 notebooks that crashed at first-pass now run yet are wrong.
  \item \textbf{The improvement comes early, and the second half of the budget adds no significant increase.}
  Both models separate from their own first-pass by the second round, where the 95\% interval against $k{=}1$ excludes zero on both processing measures.
  By the third round the 122B has increased $+22.9\%$ executability and $+21.1\%$ output correct, and the 27B $+22.9\%$ and $+22.8\%$.
  From 15 to 30 rounds, the 122B increases $+4.3\%$ executability ($p=0.25$) and $+7.0\%$ output correct ($p=0.125$), the 27B $+2.9\%$ and $+1.8\%$ ($p \geq 0.69$), and no visualisation measure changes significantly, so no increase after the eighth round is significant (Table~\ref{tab:rq2_curve}).
\end{itemize}


\textit{RQ2.2. \rqtwotwoq}

\begin{table}[t]
\centering
\caption{(RQ2.2) Round selection at five revision budgets, the last-round rule against the best-round rule. Marks test the difference; at $k{=}1$ both rules commit the only round.}
\label{tab:rq2_commit}
\begin{tabular}{lcc|ccc|c}
\toprule
& \multicolumn{3}{c}{Runs error-free} & \multicolumn{3}{c}{Output correct} \\
\cmidrule(lr){2-4}\cmidrule(lr){5-7}
$k$ & Last & Best & $\Delta$ & Last & Best & $\Delta$ \\
\midrule
\multicolumn{7}{l}{\emph{122B}} \\
1  & 50.0 & 50.0 & $0.0$ & 38.6 & 38.6 & $0.0$ \\
3  & 54.3 & 72.9 & \up{$+18.6$\,***} & 49.1 & 59.6 & $+10.5$ \\
8  & 61.4 & 84.3 & \up{$+22.9$\,***} & 61.4 & 66.7 & $+5.3$ \\
15 & 62.9 & 85.7 & \up{$+22.9$\,***} & 57.9 & 73.7 & \up{$+15.8$\,*} \\
30 & 75.7 & 90.0 & \up{$+14.3$\,**}  & 70.2 & 80.7 & $+10.5$ \\
\midrule
\multicolumn{7}{l}{\emph{27B}} \\
1  & 21.4 & 21.4 & $0.0$ & 10.5 & 10.5 & $0.0$ \\
3  & 38.6 & 44.3 & $+5.7$ & 29.8 & 33.3 & $+3.5$ \\
8  & 42.9 & 67.1 & \up{$+24.3$\,***} & 33.3 & 50.9 & $+17.5$ \\
15 & 58.6 & 75.7 & \up{$+17.1$\,**} & 47.4 & 59.6 & $+12.3$ \\
30 & 67.1 & 78.6 & $+11.4$ & 61.4 & 61.4 & $0.0$ \\
\bottomrule
\end{tabular}

\vspace{2pt}
{\scriptsize Exact McNemar: *** $p<0.001$, ** $p<0.01$, * $p<0.05$; unmarked $p>0.05$, 
}
\end{table}

Table~\ref{tab:rq2_commit} shows the results of RQ2.2, where we compare the selection rules of the last round against the best round.
Our findings show that:

\begin{itemize}
  \item \textbf{Committing to the best round rather than the last round increases executability more than the second half of the budget does.}
  For the 122B, the best-round rule increases executability by up to $+22.9\%$ over the last-round rule and output correct by up to $+15.8\%$ (Table~\ref{tab:rq2_commit}), while the second half of the budget increases them by $+4.3\%$ and $+7.0\%$ (Table~\ref{tab:rq2_curve}).
  For the 27B, the difference between the two rules peaks at eight rounds ($+24.3\%$ executability, $+17.5\%$ output correct) and disappears on output correct by thirty rounds.
  The difference exists because a later round can break code that an earlier round had running, which the recorded execution status shows at commit time.
  Between 15 and 30 rounds, the last-round rule's rates rise by $+12.9\%$ executability and $+12.3\%$ output correct (raw $p=0.023$ and $0.016$), so the difference narrows but remains.
  \item \textbf{Round selection improves executability more than output correct, because the loop directly observes execution but only estimates correctness.}
  On executability, the best-round rule increases the rate significantly at every budget for the 122B and at eight and fifteen rounds for the 27B.
  In contrast, on output correct, the best-round rule increases the rate significantly only at fifteen rounds for the 122B, and not at all for the 27B over the thirty rounds (Table~\ref{tab:rq2_commit}).
  Round selection therefore has the same limitation as revision.
  Whether a round runs is measured, whereas whether it is right is only estimated by the critic agent, which the difference in results reflects.
\end{itemize}

\subsection*{RQ3. \rqthreeq}
\label{sec:results:rq3}


Table~\ref{tab:rq3_taxonomy} shows the results of RQ3, where we classify the failure of the committed code of the 122B's full 30-round budget into nine pre-defined codes.
Of the 127 task rows the benchmark can score (57 processing, 70 visualisation), 95 are scored right and 32 wrong (11 processing, 21 visualisation); we coded all 32 failures.
Our findings show that:

\begin{table}[t]
\centering
\caption{(RQ3) Failure modes of the tasks the benchmark scored as wrong at 122B thirty rounds, with the critic agent's grade.}
\label{tab:rq3_taxonomy}
\begin{tabular}{lrrcc}
\toprule
Code & $n$ & Share & Median grade & Graded $\geq 8$ \\
\midrule
Wrong method        &  9 & 28.1\% & 9   & 6 / 9 \\
Wrong parameter     &  5 & 15.6\% & 9   & 3 / 5 \\
Incomplete          &  3 &  9.4\% & 9   & 3 / 3 \\
Presentation        &  2 &  6.2\% & 9.5 & 2 / 2 \\
Valid alternative   &  5 & 15.6\% & 10  & 5 / 5 \\
Crash (code logic)  &  6 & 18.8\% & 0   & 1 / 6 \\
Crash (environment) &  0 &  0.0\% & --- & --- \\
No usable plot      &  1 &  3.1\% & 1   & 0 / 1 \\
Unclear             &  1 &  3.1\% & 10  & 1 / 1 \\
\midrule
All                 & 32 &        & 9   & 21 / 32 \\
\bottomrule
\end{tabular}
\end{table}

\begin{itemize}

  \item \textbf{25 of the 32 failures are true failures; wrong method and code-logic crashes are the most common types.}
  19 of the 32 carry a defect code.
  The wrong method is the largest (9; e.g., a periodogram computed over a hand-made grid of three frequencies), followed by wrong parameter (5), incomplete (3) and presentation (2).
  Six more are crashes from the code's own logic (e.g., a query string passed in the wrong argument position).
  The remaining seven are not true failures.
  Five are valid alternatives that the strict reference rejects, one rendered no figure, and one is unclear (the judge returned no verdict).
  The valid alternatives reflect the strictness of the reference rather than an error of the agent.
  Three rendered more than one figure, which the judge marks \textit{VisFail}, one combined the requested panels into a single figure, marked \textit{Major Error}, and one uses a variable that
  does not match the reference.

  \item \textbf{The critic agent cannot identify the scientifically wrong tasks, grading 21 of the 26 failures that ran at 8 or above out of 10.}
  Of the 26 failures whose code ran, the critic agent graded 21 at 8 or higher (81\%), nearly as often as the code the benchmark scores right (82 of 95, 86\%).
  14 of the 18 named defects that ran are graded 8 or higher (median 9), all five valid alternatives are graded 10, and the critic agent's written findings name only 4 of the 18 defects.
  The six tasks graded 0 are the ones that crashed in the agent's own kernel (five code-logic crashes and one wrong parameter), so the grade reflects what the critic agent can observe, an error, and not what it cannot, the science.
  The two halves show this directly.
  Of the 11 processing failures, 5 are crashes, which the critic agent observes in the execution output.
  Of the 21 visualisation failures, 20 run without error, and the critic agent, which never sees the figure, has nothing to observe.

\end{itemize}

\section{Discussion}
\label{sec:discussion}


\subsection{A Local Model in a Loop Reaches Frontier Single-Pass Quality in Early Rounds}
\label{sec:discussion:rounds}

A local model is an option when the data of an ongoing study cannot leave the institution, under governance rules for personal data or the proprietary period of an observatory~\cite{nixon2026agenticcoding,  eso2026dataaccess}. 
Therefore, the practical question of whether a local model can reach a frontier model on the same tasks is essential. 
Our findings show that, on processing tasks, a local model in a loop reaches a single-pass frontier within a few rounds.
Specifically, the 122B reaches the single-pass rate of every frontier model in five rounds and can significantly exceed all three at the end of the experiment (Table~\ref{tab:rq1_crossing}).
Additionally, the improvement comes early. Both models separate from their first-pass by the second round, and no increase after the eighth round is significant (Table~\ref{tab:rq2_curve}).
In this study, we deliberately run every task to a fixed budget of 30 rounds and stop early only at a perfect grade, which is a strict rule. 
A deployed loop does not need this rule. 
A loop that stops once the critic agent's grade no longer changes might spend fewer rounds for the same result, which we did not test.
These results suggest that a local model in a loop, given a suitable budget, can substitute for a frontier model on processing code, at the model sizes tested here.

\textit{Future work} should study a local-first policy: characterize the tasks a local loop cannot resolve at any budget, and escalate only those to a frontier model, so that frontier calls and the accompanying data transfer occur only where necessary.


\subsection{Round Selection Is Worth More Than a Larger Budget}
\label{sec:discussion:commit}

Round selection decides which of the produced rounds the agent commits as its answer, and it matters more than how long the agent revises.
Committing to the best round rather than the last increases executability by up to $+22.9\%$ and output correct by up to $+15.8\%$ for the 122B, more than the second half of the budget does (Table~\ref{tab:rq2_commit}).
Selecting among candidates is an established design in agents for machine-learning engineering: AIDE~\cite{jiang2025aide} keeps the best node of a solution tree, AIRA~\cite{toledo2025aira} compares greedy, Monte Carlo and evolutionary search policies over such trees, and The AI Scientist v2~\cite{yamada2025aiscientistv2} adopts the same tree search.
Our results show that the design transfers to scientific code, where the loop is linear and the grade is a critic agent's score rather than a task metric.

Two design decisions remain open.
The first is the grade, since the improvement is larger on executability, which the loop measures, than on output correct, which the critic agent only estimates (RQ2.2).
The second is the selection policy, that is, how to balance revising the current best round against exploring an alternative draft, which the search policies above address for a measured metric but which is untested for an estimated one.

\textit{Future work} should design round selection as its own stage, with a grade the loop can verify, and should evaluate exploration policies under an estimated grade.

\subsection{The Oracle Gap Is a Limit of the Grade, Not of Revision}
\label{sec:discussion:oracle}

The oracle gap is the rate of code that runs yet is scientifically wrong.
Revision increases executability because an execution error is directly observed and fed back, whereas output correct increases less because a scientific error is only estimated by the critic agent.
The grade is the design decision raised in the previous discussion (Section~\ref{sec:discussion:commit}), where both the revision and the round selection depend on this grade from what the critic agent observes.
Since this observation differs between the two task types, the gap is likely to have a different cause due to the following reasons.

On processing tasks, the critic agent observes both the code and its output, and the gap narrows from 12.3\% to 8.8\% for the 122B over thirty rounds, although not significantly (RQ2.1).
The failures that remain are scientific (wrong method, wrong parameter), and the critic agent grades 14 of the 18 coded defects at 8 or above (RQ3).
Therefore, what is missing is the agent's knowledge of science.
This agrees with previous findings that a model does not correct its own reasoning without external feedback~\cite{huang2024selfcorrect}, that self-repair is bounded by the quality of the feedback~\cite{olausson2024selfrepair}, and that a model rates its own output favourably~\cite{panickssery2024selfpreference}.

On visualisation tasks, the critic agent observes only the execution and not the figure, so the gap widens, from 21.4\% to 28.6\% for the 122B and from 12.9\% to 30.0\% for the 27B, as nearly every figure comes to render while 20 of the 21 remaining failures run without error.
Therefore, what is missing is the agent's observation of the figure.
SciDER~\cite{scider2026} refines figures with image feedback but does not report a comparison with the processing task.
It therefore remains open whether knowledge is also missing on visualisation tasks.
In both cases, the remaining failures are what human review must still catch.

\textit{Future work} should study how the critic agent can observe scientific correctness as directly as execution, from checks on intermediate variables and physical invariants (units, ranges, the direction of a magnitude axis) on processing tasks to the rendered figure on visualisation tasks, and should measure whether such observation reduces each part of the gap.

\section{Threats to Validity}
\label{sec:threats}


\paragraph{Construct Validity}
The \avb processing scorer tests agreement with the reference variables.
Therefore, a scientifically valid alternative solution can be scored as incorrect.
We mitigate this by human analysis in RQ3, where 5 of the 32 failures were coded as valid alternatives, and we interpret these scores as agreement with the reference, not as proof that every rejected solution is scientifically wrong.

The benchmark's released cache cannot load the reference variables for 13 of the 70 notebooks, so no model can pass the processing correctness test on those 13 notebooks.
We mitigate this by reporting processing output correct and the processing oracle gap over the other 57 notebooks, and every other measure over all 70 notebooks.
Excluding the 13 notebooks changes the rates and effect sizes but not the paired-test $p$-values, because the excluded results agree across models.

The benchmark validated the original visualisation judge, Claude 3.5 Sonnet, against five astronomers~\cite{joseph2025astrovisbench}.
Claude 3.5 Sonnet is retired, so we use a successor model from the same family, Claude Sonnet 5, which has not been re-validated.
We mitigate this by interpreting visualisation scores through comparisons within this study, where every series is judged by the same model.

The judge shares a model family with Claude Opus 5, and self-preference of an evaluator for the same family has been documented~\cite{panickssery2024selfpreference}.
If self-preference has an impact in this study, the judge favours Claude Opus 5, so our agent's lead over that baseline is understated rather than overstated.
We mitigate this by reading the lead over Opus 5 as a lower bound.

One author coded the RQ3 failures without a second coder.
We mitigate this by coding from the benchmark's evidence with the critic agent's grade hidden, and by reporting the benchmark's verdict alongside each code.

\paragraph{Internal Validity}
We compare revision budgets and round-selection rules on the recorded rounds of the same notebooks, so no difference in task sampling can confound the comparisons.
However, a $k$-round prefix of a run with budget $K{=}30$ may not exactly match an independent run with budget $K{=}k$.
We accept this, since the loop and agents never see the budget and stop early only at a perfect grade.

Grading itself can vary between passes, which could produce the round-selection difference.
We mitigate this by checking the 37 notebooks whose committed code was identical under both rules and therefore scored twice; none changed verdict on executability, output correct or rendering.

Each local model was run once and is likely not fully deterministic, so an independent run could produce different rates.
We mitigate this by reading every comparison as a paired difference within one run, and we acknowledge that the single-pass baselines and the first-pass rows each rest on one draw.

\paragraph{External Validity}
We use one astronomy benchmark and two locally served Qwen models, so the findings may not generalise to other domains, model families or settings.
We mitigate this by reporting two models that differ in size and architecture, and by releasing the harness so that the study can be repeated on another benchmark or model.

Each model acts as its own critic agent.
An independent critic agent or scientific checks could change round selection and the remaining failures, which we leave to future work.
We mitigate this by hiding the critic agent's grade from the RQ3 human coder.

The public notebooks may overlap with the models' training data, which would inflate absolute scores and could bias the cross-model comparisons.
We mitigate this by reading the main results as differences within one run, where every round shares the same tasks and conditions.
We compare the revised local code with the frontier code, without equalising the revision or compute budgets.

\paragraph{Conclusion Validity}
We use paired exact two-sided McNemar tests and Newcombe confidence intervals (57 notebooks for processing output correct, 70 otherwise), with Holm correction within the comparison families.
At this sample size a 95\% confidence interval on a rate difference spans about 24\% to 36\% of absolute rate, so a difference of about 10\% cannot be distinguished from zero, and we read such differences as unresolved rather than as absent.

The crossing budget is the first of 30 rounds whose observed rate reaches a baseline, so searching over 30 noisy rounds can make the crossing appear early.
We mitigate this by reporting the separating budget beside the crossing budget, and by making no significance claim on the crossing budget alone.
The separating budget is the first of 30 pointwise intervals that excludes zero, with no correction across the rounds, so the separating budget carries no family-wise guarantee.
We mitigate this by testing the full budget ($k{=}30$) against every baseline with Holm correction, which is where the paper's significance claims rest.
In borderline cases the interval and the exact McNemar $p$-value can disagree, which Table~\ref{tab:rq1_crossing} marks.
\section{Conclusion}
\label{sec:conclusion}


We introduced \looplab, a harness that runs a self-adaptive coding agent on a local LLM.
Our main research question is how far such an agent is from frontier models on scientific tasks.
We conduct an extensive experiment, running \looplab over 70 \avb notebooks with two local models, compared with three frontier models as baselines.
Three conclusions follow.
First, a local model in a loop reaches frontier single-pass quality in early rounds, within five rounds for the 122B on processing tasks, and a local-first policy that escalates only unresolved tasks to a frontier model is a direction worth pursuing.
Second, round selection is worth more than a larger budget, and the grade used to select is the open design decision.
Third, the oracle gap between executable and scientifically correct code is a limit of that grade rather than of revision, since the critic agent observes execution directly but only estimates correctness; code that runs without error therefore passes the loop while remaining scientifically wrong, and a human must still catch what the agent cannot.
Future work should study how agents for scientific code can observe scientific correctness as directly as they observe execution, and whether such observation reduces the oracle gap.


\bibliographystyle{IEEEtran}
\bibliography{references}

@inproceedings{joseph2025astrovisbench,
  author    = {Sebastian Antony Joseph and Syed Murtaza Husain and Stella S. R. Offner and St{\'e}phanie Juneau and Paul Torrey and Adam S. Bolton and Juan P. Farias and Niall Gaffney and Greg Durrett and Junyi Jessy Li},
  title     = {{AstroVisBench}: A Code Benchmark for Scientific Computing and Visualization in Astronomy},
  booktitle = {NeurIPS Datasets and Benchmarks Track},
  year      = {2025},
  note      = {arXiv:2505.20538}
}

@misc{jiang2025aide,
  author = {Zhengyao Jiang and Dominik Schmidt and Dhruv Srikanth and Dixing Xu and Ian Kaplan and Deniss Jacenko and Yuxiang Wu},
  title  = {{AIDE}: {AI}-Driven Exploration in the Space of Code},
  year   = {2025},
  eprint = {2502.13138},
  archiveprefix = {arXiv}
}

@misc{yamada2025aiscientistv2,
  author = {Yutaro Yamada and Robert Tjarko Lange and Cong Lu and Shengran Hu and Chris Lu and Jakob Foerster and Jeff Clune and David Ha},
  title  = {The {AI} {Scientist}-v2: Workshop-Level Automated Scientific Discovery via Agentic Tree Search},
  year   = {2025},
  eprint = {2504.08066},
  archiveprefix = {arXiv}
}

@misc{lu2024aiscientist,
  author = {Chris Lu and Cong Lu and Robert Tjarko Lange and Jakob Foerster and Jeff Clune and David Ha},
  title  = {The {AI} {Scientist}: Towards Fully Automated Open-Ended Scientific Discovery},
  year   = {2024},
  eprint = {2408.06292},
  archiveprefix = {arXiv}
}

@misc{moss2025aicosmologist,
  author = {Adam Moss},
  title  = {The {AI} {Cosmologist} {I}: An Agentic System for Automated Data Analysis},
  year   = {2025},
  eprint = {2504.03424},
  archiveprefix = {arXiv}
}

@article{wang2024starwhisper,
  author  = {Cunshi Wang and Yu Zhang and Yuyang Li and Xinjie Hu and Yiming Mao and Xunhao Chen and Pengliang Du and Rui Wang and Ying Wu and Hang Yang and Yansong Li and Beichuan Wang and Haiyang Mu and Xiaohan Chen and Shunxuan He and Hao Mo and Liyue Zhang and Lin Du and Yunning Zhao and Jianfeng Tian and Liang Ge and Yongna Mao and Shengming Li and Zheng Wang and Xiaomeng Lu and Jinhang Zou and Yang Huang and Ningchen Sun and Jie Zheng and Min He and Yu Bai and Junjie Jin and Hong Wu and Jifeng Liu},
  title   = {{StarWhisper} {Telescope}: an {AI} framework for automating end-to-end astronomical observations},
  journal = {Communications Engineering},
  volume  = {4},
  number  = {1},
  pages   = {184},
  year    = {2025},
  doi     = {10.1038/s44172-025-00520-4},
  note    = {arXiv:2412.06412}
}

@inproceedings{chen2024scienceagentbench,
  author    = {Ziru Chen and Shijie Chen and Yuting Ning and Qianheng Zhang and Boshi Wang and Botao Yu and Yifei Li and Zeyi Liao and Chen Wei and Zitong Lu and Vishal Dey and Mingyi Xue and Frazier N. Baker and Benjamin Burns and Daniel Adu-Ampratwum and Xuhui Huang and Xia Ning and Song Gao and Yu Su and Huan Sun},
  title     = {{ScienceAgentBench}: Toward Rigorous Assessment of Language Agents for Data-Driven Scientific Discovery},
  booktitle = {ICLR},
  year      = {2025},
  note      = {arXiv:2410.05080}
}

@misc{scider2026,
  author        = {Ke Lin and Owais Aijaz and Yilin Lu and Yiyang Luo and Xuehang Guo and Preslav Nakov},
  title         = {{SciDER}: Scientific Data-centric End-to-end Researcher},
  year          = {2026},
  eprint        = {2603.01421},
  archiveprefix = {arXiv}
}

@misc{rawat2026plausible,
  author        = {Shivam Rawat and Lucie Flek},
  title         = {Plausible but Wrong: A case study on Agentic Failures in Astrophysical Workflows},
  year          = {2026},
  eprint        = {2604.25345},
  archiveprefix = {arXiv}
}

@misc{replicationbench2025,
  author        = {Christine Ye and Sihan Yuan and Suchetha Cooray and Steven Dillmann and Ian L. V. Roque and Dalya Baron and Philipp Frank and Sergio Martin-Alvarez and Nolan Koblischke and Frank J Qu and Diyi Yang and Risa Wechsler and Ioana Ciuca},
  title         = {{ReplicationBench}: Can {AI} Agents Replicate Astrophysics Research Papers?},
  year          = {2025},
  eprint        = {2510.24591},
  archiveprefix = {arXiv}
}

@misc{si2025ideation,
  author        = {Chenglei Si and Tatsunori Hashimoto and Diyi Yang},
  title         = {The Ideation-Execution Gap: Execution Outcomes of {LLM}-Generated versus Human Research Ideas},
  year          = {2025},
  eprint        = {2506.20803},
  archiveprefix = {arXiv}
}

@inproceedings{yang2024matplotagent,
  author    = {Zhiyu Yang and Zihan Zhou and Shuo Wang and Xin Cong and Xu Han and Yukun Yan and Zhenghao Liu and Zhixing Tan and Pengyuan Liu and Dong Yu and Zhiyuan Liu and Xiaodong Shi and Maosong Sun},
  title     = {{MatPlotAgent}: Method and Evaluation for {LLM}-Based Agentic Scientific Data Visualization},
  booktitle = {Findings of the Association for Computational Linguistics: ACL 2024},
  pages     = {11789--11804},
  year      = {2024},
  doi       = {10.18653/v1/2024.findings-acl.701}
}

@inproceedings{chen2024selfdebug,
  author    = {Xinyun Chen and Maxwell Lin and Nathanael Sch\"{a}rli and Denny Zhou},
  title     = {Teaching Large Language Models to Self-Debug},
  booktitle = {ICLR},
  year      = {2024},
  note      = {arXiv:2304.05128}
}

@inproceedings{huang2024selfcorrect,
  author    = {Jie Huang and Xinyun Chen and Swaroop Mishra and Huaixiu Steven Zheng and Adams Wei Yu and Xinying Song and Denny Zhou},
  title     = {Large Language Models Cannot Self-Correct Reasoning Yet},
  booktitle = {ICLR},
  year      = {2024},
  note      = {arXiv:2310.01798}
}

@inproceedings{mlebench2024,
  author    = {Jun Shern Chan and Neil Chowdhury and Oliver Jaffe and James Aung and Dane Sherburn and Evan Mays and Giulio Starace and Kevin Liu and Leon Maksin and Tejal Patwardhan and Lilian Weng and Aleksander M\k{a}dry},
  title     = {{MLE}-bench: Evaluating Machine Learning Agents on Machine Learning Engineering},
  booktitle = {ICLR},
  year      = {2025},
  note      = {arXiv:2410.07095}
}

@inproceedings{scicode2024,
  author    = {Minyang Tian and Luyu Gao and Shizhuo Dylan Zhang and Xinan Chen and Cunwei Fan and Xuefei Guo and Roland Haas and Pan Ji and Kittithat Krongchon and Yao Li and Shengyan Liu and Di Luo and Yutao Ma and Hao Tong and Kha Trinh and Chenyu Tian and Zihan Wang and Bohao Wu and Yanyu Xiong and Shengzhu Yin and Minhui Zhu and Kilian Lieret and Yanxin Lu and Genglin Liu and Yufeng Du and Tianhua Tao and Ofir Press and Jamie Callan and Eliu Huerta and Hao Peng},
  title     = {{SciCode}: A Research Coding Benchmark Curated by Scientists},
  booktitle = {NeurIPS Datasets and Benchmarks Track},
  year      = {2024},
  note      = {arXiv:2407.13168}
}

@misc{cmbagent2025,
  author        = {Licong Xu and Milind Sarkar and Anto I. Lonappan and {\'I}{\~n}igo Zubeldia and Pablo Villanueva-Domingo and Santiago Casas and Christian Fidler and Chetana Amancharla and Ujjwal Tiwari and Adrian Bayer and Chadi Ait Ekioui and Miles Cranmer and Adrian Dimitrov and James Fergusson and Kahaan Gandhi and Sven Krippendorf and Andrew Laverick and Julien Lesgourgues and Antony Lewis and Thomas Meier and Blake Sherwin and Kristen Surrao and Francisco Villaescusa-Navarro and Chi Wang and Xueqing Xu and Boris Bolliet},
  title         = {Open Source Planning \& Control System with Language Agents for Autonomous Scientific Discovery},
  year          = {2025},
  eprint        = {2507.07257},
  archiveprefix = {arXiv},
  note          = {ICML 2025 Workshop on Machine Learning for Astrophysics}
}

@misc{denario2025,
  author        = {Francisco Villaescusa-Navarro and Boris Bolliet and Pablo Villanueva-Domingo and Adrian E. Bayer and Aidan Acquah and Chetana Amancharla and Almog Barzilay-Siegal and Pablo Bermejo and Camille Bilodeau and Pablo C{\'a}rdenas Ram{\'i}rez and Miles Cranmer and Urbano L. Fran{\c c}a and ChangHoon Hahn and Yan-Fei Jiang and Raul Jimenez and Jun-Young Lee and Antonio Lerario and Osman Mamun and Thomas Meier and Anupam A. Ojha and Pavlos Protopapas and Shimanto Roy and David N. Spergel and Pedro Taranc{\'o}n-{\'A}lvarez and Ujjwal Tiwari and Matteo Viel and Digvijay Wadekar and Chi Wang and Bonny Y. Wang and Licong Xu and Yossi Yovel and Shuwen Yue and Wen-Han Zhou and Qiyao Zhu and Jiajun Zou and {\'I}{\~n}igo Zubeldia},
  title         = {The {Denario} project: Deep knowledge {AI} agents for scientific discovery},
  year          = {2025},
  eprint        = {2510.26887},
  archiveprefix = {arXiv}
}

@misc{toledo2025aira,
  author        = {Edan Toledo and Karen Hambardzumyan and Martin Josifoski and Rishi Hazra and Nicolas Baldwin and Alexis Audran-Reiss and Michael Kuchnik and Despoina Magka and Minqi Jiang and Alisia Maria Lupidi and Andrei Lupu and Roberta Raileanu and Kelvin Niu and Tatiana Shavrina and Jean-Christophe Gagnon-Audet and Michael Shvartsman and Shagun Sodhani and Alexander H. Miller and Abhishek Charnalia and Derek Dunfield and Carole-Jean Wu and Pontus Stenetorp and Nicola Cancedda and Jakob Nicolaus Foerster and Yoram Bachrach},
  title         = {{AI} Research Agents for Machine Learning: Search, Exploration, and Generalization in {MLE}-bench},
  year          = {2025},
  eprint        = {2507.02554},
  archiveprefix = {arXiv}
}

@article{yamada2026endtoend,
  author  = {Chris Lu and Cong Lu and Robert Tjarko Lange and Yutaro Yamada and Shengran Hu and Jakob Foerster and David Ha and Jeff Clune},
  title   = {Towards end-to-end automation of {AI} research},
  journal = {Nature},
  volume  = {651},
  number  = {8107},
  pages   = {914--919},
  year    = {2026},
  doi     = {10.1038/s41586-026-10265-5},
  note    = {arXiv:2606.15497}
}

@article{kephart2003autonomic,
  author  = {Jeffrey O. Kephart and David M. Chess},
  title   = {The Vision of Autonomic Computing},
  journal = {Computer},
  volume  = {36},
  number  = {1},
  pages   = {41--50},
  year    = {2003},
  doi     = {10.1109/MC.2003.1160055}
}

@book{weyns2020sas,
  author    = {Danny Weyns},
  title     = {An Introduction to Self-adaptive Systems: A Contemporary Software Engineering Perspective},
  publisher = {Wiley-IEEE Press},
  year      = {2020},
  isbn      = {978-1-119-57494-1},
  doi       = {10.1002/9781119574910}
}

@inproceedings{li2024llmsas,
  author    = {Jialong Li and Mingyue Zhang and Nianyu Li and Danny Weyns and Zhi Jin and Kenji Tei},
  title     = {Exploring the Potential of Large Language Models in Self-adaptive Systems},
  booktitle = {Proc. 19th Int. Symp. Software Engineering for Adaptive and Self-Managing Systems (SEAMS)},
  pages     = {77--83},
  year      = {2024},
  doi       = {10.1145/3643915.3644088},
  note      = {arXiv:2401.07534}
}

@article{li2025genaisas,
  author    = {Jialong Li and Mingyue Zhang and Nianyu Li and Danny Weyns and Zhi Jin and Kenji Tei},
  title     = {Generative {AI} for Self-Adaptive Systems: State of the Art and Research Roadmap},
  journal   = {ACM Transactions on Autonomous and Adaptive Systems},
  volume    = {19},
  number    = {3},
  pages     = {1--60},
  year      = {2024},
  doi       = {10.1145/3686803},
  note      = {arXiv:2512.04680}
}

@inproceedings{donakanti2024reimagining,
  author    = {Raghav Donakanti and Prakhar Jain and Shubham Kulkarni and Karthik Vaidhyanathan},
  title     = {Reimagining Self-Adaptation in the Age of Large Language Models},
  booktitle = {2024 IEEE 21st Int. Conf. Software Architecture Companion (ICSA-C)},
  pages     = {171--174},
  year      = {2024},
  doi       = {10.1109/ICSA-C63560.2024.00036},
  note      = {arXiv:2404.09866}
}

@inproceedings{maia2026maper,
  author    = {Lucas Alves and Gabriel Luiz Barros De Oliveira and Matheus Chagas and Alan Bandeira and Paulo Henrique Maia and Cleilton Rocha},
  title     = {{MAPER}: Extending {MAPE-K} with {LLM}-Based Reasoning to Manage Unanticipated Situations in Self-Adaptive Systems},
  booktitle = {Proc. 21st Int. Conf. Software Engineering for Adaptive and Self-Managing Systems (SEAMS)},
  pages     = {239--250},
  year      = {2026},
  doi       = {10.1145/3788550.3794886}
}

@inproceedings{fahim2026selfevolve,
  author    = {Md Asif Iqbal Fahim and Oluwadamilola Adebayo and Alessio Ferrari},
  title     = {Software Self-Extension with {SelfEvolve}: an Agentic Architecture for Runtime Code Generation},
  booktitle = {Proc. 21st Int. Conf. Software Engineering for Adaptive and Self-Managing Systems (SEAMS)},
  pages     = {74--79},
  year      = {2026},
  doi       = {10.1145/3788550.3794870},
  note      = {arXiv:2604.16314}
}

@inproceedings{panickssery2024selfpreference,
  author    = {Arjun Panickssery and Samuel R. Bowman and Shi Feng},
  title     = {{LLM} Evaluators Recognize and Favor Their Own Generations},
  booktitle = {Advances in Neural Information Processing Systems},
  volume    = {37},
  year      = {2024},
  doi       = {10.52202/079017-2197},
  note      = {arXiv:2404.13076}
}

@inproceedings{madaan2023selfrefine,
  author    = {Aman Madaan and Niket Tandon and Prakhar Gupta and Skyler Hallinan and Luyu Gao and Sarah Wiegreffe and Uri Alon and Nouha Dziri and Shrimai Prabhumoye and Yiming Yang and Shashank Gupta and Bodhisattwa Prasad Majumder and Katherine Hermann and Sean Welleck and Amir Yazdanbakhsh and Peter Clark},
  title     = {Self-Refine: Iterative Refinement with Self-Feedback},
  booktitle = {NeurIPS},
  year      = {2023},
  note      = {arXiv:2303.17651}
}

@inproceedings{olausson2024selfrepair,
  author    = {Theo X. Olausson and Jeevana Priya Inala and Chenglong Wang and Jianfeng Gao and Armando Solar-Lezama},
  title     = {Is Self-Repair a Silver Bullet for Code Generation?},
  booktitle = {ICLR},
  year      = {2024},
  note      = {arXiv:2306.09896}
}

@misc{arimbur2026howmanytries,
  author       = {Johin Johny Arimbur},
  title        = {How Many Tries Does It Take? Iterative Self-Repair in {LLM} Code Generation Across Model Scales and Benchmarks},
  year         = {2026},
  eprint       = {2604.10508},
  archivePrefix= {arXiv},
  howpublished = {arXiv:2604.10508}
}

@misc{kiecker2026threemagic,
  author       = {Tobias Kiecker and Eik Reichmann and Hosung Kang and Gabin An and Lars Grunske},
  title        = {Is Three the Magic Number? An Empirical Evaluation of {LLM}-Based Repair Loops},
  year         = {2026},
  eprint       = {2607.05197},
  archivePrefix= {arXiv},
  howpublished = {arXiv:2607.05197}
}

@article{adnan2025debuggingdecay,
  author       = {Muntasir Adnan and Carlos C. N. Kuhn},
  title        = {Measuring and Mitigating Debugging Effectiveness Decay in Code Language Models},
  journal      = {Scientific Reports},
  volume       = {15},
  number       = {1},
  pages        = {44120},
  year         = {2025},
  doi          = {10.1038/s41598-025-27846-5},
  note         = {Preprint: arXiv:2506.18403, ``The Debugging Decay Index''}
}

@article{newcombe1998paired,
  author  = {Newcombe, Robert G.},
  title   = {Improved Confidence Intervals for the Difference Between Binomial Proportions Based on Paired Data},
  journal = {Statistics in Medicine},
  volume  = {17},
  number  = {22},
  pages   = {2635--2650},
  year    = {1998},
  doi     = {10.1002/(SICI)1097-0258(19981130)17:22<2635::AID-SIM954>3.0.CO;2-C}
}

@misc{sun2026healer,
  author    = {Zhensu Sun and Haotian Zhu and Bowen Xu and Xiaoning Du and Li Li and David Lo},
  title     = {Towards Agentic Runtime Healing},
  year      = {2026},
  howpublished = {arXiv:2408.01055},
  note      = {Accepted at Communications of the ACM}
}

@misc{nixon2026agenticcoding,
    author     = {Mack Nixon and Liam Wright and Yevgeniya Kovalchuk and Alison Fang-Wei Wu and Martin Danka and Andy Boyd and David Bann},
    title         = {Agentic Coding without the Cloud: Evaluating Open-Weight Large Language Models on Longitudinal Data Preparation Tasks},
    year          = {2026},
    eprint        = {2607.21482},
    archiveprefix = {arXiv}
}

@online{openai2026codex,
  author = {OpenAI},
  title = {{Codex} The same powerful coding agent—now in ChatGPT.},
  year = 2026,
  url = {https://openai.com/codex/},
  urldate = {2026-08-26}
}

@online{google2026gemini,
  author = {Google},
  title = {{Gemini}, Build  debug \& deploy with AI},
  year = 2026,
  url = {https://geminicli.com},
  urldate = {2026-10-21}
}

@online{anthropic2026claude,
  author = {Anthropic},
  title = {{Claude Code} by Anthropic | AI Coding Agent, Terminal, IDE},
  year = 2026,
  url = {https://claude.com/product/claude-code},
  urldate = {2026-08-26}
}

@online{openai2026sol6,
  author = {OpenAI},
  title = {GPT-6 Sol},
  year = 2026,
  url = {https://developers.openai.com/api/docs/models/gpt-6-sol},
  urldate = {2026-10-21}
}

@online{google2026geminipro,
  author = {Google},
  title = {Gemini 3.1 Pro preview},
  year = 2026,
  url = {https://ai.google.dev/gemini-api/docs/models/gemini-3.1-pro-preview},
  urldate = {2026-10-21}
}

@online{anthropic2026opus5,
  author = {Anthropic},
  title = {Claude Opus 5},
  year = 2026,
  url = {https://platform.claude.com/docs/en/models/opus-5/overview},
  urldate = {2026-10-21}
}

@online{anthropic2026sonnet5,
  author = {Anthropic},
  title = {Claude Sonnet 5},
  year = 2026,
  url = {https://platform.claude.com/docs/en/models/sonnet-5/overview},
  urldate = {2026-10-21}
}

@online{eso2026dataaccess,
  author = {European Southern Observatory (ESO)},
  title = {Data Access Policy for ESO Data held in the ESO Science Archive Facility},
  year = 2026,
  url = {https://archive.eso.org/cms/eso-data-access-policy.html},
  urldate = {2026-10-21}
}

@misc{qwen38,
    title = {{Qwen3.8-Max}: A New Bar for Coding and Cowork},
    url = {https://qwen.ai/blog?id=qwen3.8},
    author = {{Qwen Team}},
    month = {August},
    year = {2026}
}

@misc{qwen3.5,
    title  = {{Qwen3.5}: Towards Native Multimodal Agents},
    author = {{Qwen Team}},
    month  = {February},
    year   = {2026},
    url    = {https://qwen.ai/blog?id=qwen3.5}
}

@online{ollama2026ollama,
  author = {Ollama},
  title = {Ollama is the most popular way to build with open models.},
  year = 2026,
  url = {https://ollama.com},
  urldate = {2026-10-21}
}

@article{mcnemar1947note,
  author  = {McNemar, Quinn},
  title   = {Note on the sampling error of the difference between correlated proportions or percentages},
  journal = {Psychometrika},
  volume  = {12},
  number  = {2},
  pages   = {153--157},
  year    = {1947},
  doi     = {10.1007/BF02295996}
}

@article{holm1979simple,
  author  = {Holm, Sture},
  title   = {A simple sequentially rejective multiple test procedure},
  journal = {Scandinavian Journal of Statistics},
  volume  = {6},
  number  = {2},
  pages   = {65--70},
  year    = {1979}
}

@inproceedings{ding2024hybrid,
  author    = {Dujian Ding and Ankur Mallick and Chi Wang and Robert Sim and Subhabrata Mukherjee and Victor R{\"u}hle and Laks V. S. Lakshmanan and Ahmed Hassan Awadallah},
  title     = {Hybrid {LLM}: Cost-Efficient and Quality-Aware Query Routing},
  booktitle = {International Conference on Learning Representations (ICLR)},
  year      = {2024},
  eprint    = {2404.14618},
  archiveprefix = {arXiv}
}

@misc{cottier2024openmodels,
  author = {Ben Cottier and Josh You and Natalia Martemianova and David Owen},
  title  = {How Far Behind Are Open Models?},
  howpublished = {Epoch AI report, \url{https://epoch.ai/blog/open-models-report}},
  year   = {2024},
  month  = nov
}

@inproceedings{stachura2025openweight,
  author    = {Damian Stachura and Joanna Konieczna and Artur Nowak},
  title     = {Are Smaller Open-Weight {LLMs} Closing the Gap to Proprietary Models for Biomedical Question Answering?},
  booktitle = {CLEF 2025 Working Notes},
  year      = {2025},
  eprint    = {2509.18843},
  archiveprefix = {arXiv}
}

@inproceedings{ong2025routellm,
  author    = {Isaac Ong and Amjad Almahairi and Vincent Wu and Wei-Lin Chiang and Tianhao Wu and Joseph E. Gonzalez and M Waleed Kadous and Ion Stoica},
  title     = {{RouteLLM}: Learning to Route {LLMs} with Preference Data},
  booktitle = {International Conference on Learning Representations (ICLR)},
  year      = {2025},
  eprint    = {2406.18665},
  archiveprefix = {arXiv}
}

@misc{looplab2026replication,
  title        = {Replication package for ``How Far Is a Local Self-Adaptive Agent from Frontier Models on Scientific Code?''},
  author       = {{Anonymous Authors}},
  year         = {2026},
  howpublished = {\url{https://anonymous.4open.science/r/looplab-replication-1905/}},
  note         = {Accessed 2026-10-24}
}

\end{document}